\pdfoutput=1
\documentclass[12pt]{iopjournal}
\usepackage{amsmath,amssymb}
\usepackage{booktabs}
\usepackage[numbers,square,sort&compress]{natbib}

\makeatletter
\renewcommand{\articletype}[1]{{\vspace*{-8mm}\noindent\Large\sf Classical and Quantum Gravity}\par
  \vspace*{6mm}\noindent{\scriptsize\sf\bfseries\MakeUppercase{#1}}\par\vspace*{2mm}}
\makeatother
\hypersetup{pdftitle={GFMPE: inferring supermassive black hole binary parameters from simulated space-based detector data with gaps},
  pdfauthor={Kai Kuang, Bo Liang, Minghui Du, Wei Bian, Peng Xu, Ziren Luo},
  pdfsubject={Classical and Quantum Gravity},
  pdfkeywords={gravitational waves, space-based detectors, massive black hole binaries, data gaps, simulation-based inference, flow matching}}

\begin{document}

\articletype{Paper}

\title{GFMPE: inferring supermassive black hole binary parameters from simulated space-based detector data with gaps}

\author{Kai~Kuang$^{1}$, Bo~Liang$^{2,3,4,5,*}$, Minghui~Du$^{3,5}$, Wei~Bian$^{1,*}$, Peng~Xu$^{2,3,5,*}$ and Ziren~Luo$^{2,3,5}$}

\affil{$^1$School of Physics and Optoelectronic Engineering, Hangzhou Institute for Advanced Study, University of Chinese Academy of Sciences, Hangzhou 310024, China}

\affil{$^2$School of Fundamental Physics and Mathematical Sciences, Hangzhou Institute for Advanced Study, University of Chinese Academy of Sciences, Hangzhou 310024, China}

\affil{$^3$Center for Gravitational Wave Experiment, National Microgravity Laboratory, Institute of Mechanics, Chinese Academy of Sciences, Beijing 100190, China}

\affil{$^4$Shanghai Institute of Optics and Fine Mechanics, Chinese Academy of Sciences, Shanghai 201800, China}

\affil{$^5$Taiji Laboratory for Gravitational Wave Universe (Beijing/Hangzhou), University of Chinese Academy of Sciences, Beijing 100049, China}

\affil{$^*$Authors to whom any correspondence should be addressed.}

\email{liangbo22@mails.ucas.ac.cn, bianwei@ucas.ac.cn and xupeng@imech.ac.cn}


\begin{abstract}
The gravitational-wave signal of a supermassive black hole binary (SMBHB) stays in the band of space-based detectors for days to months, whereas scheduled maintenance and unscheduled outages are expected every few days, so it will often contain gaps. SMBHBs are the loudest sources in this band: their masses and spins trace black-hole formation and growth, their sky positions and distances enable host-galaxy identification and standard-siren cosmology, and their mergers test strong-field gravity. This science requires reliable inference from gapped data, yet standard Markov chain Monte Carlo (MCMC) analyses applied directly to such data can give inaccurate or even biased parameters. We present gap-aware flow matching posterior estimation (GFMPE), trained on simulations with a protected merger whose observations each carry a random noise realization and a random observing window, so the network learns how varying gap patterns affect the data. For a Taiji-like constellation, probability--probability tests over 1000 simulated events confirm correct posterior coverage for all eleven parameters, with Kolmogorov--Smirnov $p$-values of 0.21--0.85. For a binary at $z\approx7.5$ with a signal-to-noise ratio of 547, we compare full-band GFMPE, including merger and ringdown, with a standard MCMC using a gap-agnostic Whittle likelihood on every eighth frequency bin below 5~mHz. Both recover all eleven parameters within two standard deviations; GFMPE constrains the mass ratio and ecliptic latitude 4.9 and 2.4 times more tightly and, in this realization, lies closer to the injected coalescence time, distance, and sky position, while the MCMC better constrains the chirp mass. GFMPE thus serves gravitational-wave astrophysics and electromagnetic follow-up: the mass ratio traces black-hole growth, and the coalescence time and localization point to the host galaxy. As the window enters only through the simulator, the approach extends to inference from other gapped time series, such as other gravitational-wave sources, pulsar timing arrays, and time-domain astronomy.
\end{abstract}

\section{Introduction} \label{sec:intro}

The detection of gravitational waves (GWs) from compact binary mergers by the LIGO--Virgo--KAGRA network opened the high-frequency GW window~\cite{Abbott2016First,Abbott2021GWTC3}. Space-based detectors such as LISA~\cite{AmaroSeoane2017LISA}, Taiji~\cite{Hu2017Taiji,Ruan2020TaijiSources}, and TianQin~\cite{Luo2016TianQin} will open the millihertz band, where coalescing supermassive black hole binaries (SMBHBs) of $10^4$--$10^7\,M_\odot$ are expected to be the loudest sources, detectable out to redshifts $z\gtrsim10$. Their masses and spins distinguish between light and heavy black hole seeds and between growth by accretion and by mergers, and their distances and sky positions guide searches for electromagnetic counterparts~\cite{Klein2016MBHB}. At wider separations the same population is the leading candidate for the nanohertz background reported by pulsar timing arrays~\cite{NANOGrav2023GWB}, whose analysis has been accelerated with flow matching~\cite{Liang2026PTA} and whose coupling to matter, from isolated test masses to cosmic structure, has been studied~\cite{LiangM2024FDR,LiangM2026Equilibrium}. The merger and ringdown of these binaries, observed with signal-to-noise ratios (SNRs) of hundreds or more, will also probe strong-field gravity: the quasinormal-mode spectrum of the remnant black hole tests the no-hair theorem of general relativity~\cite{Berti2006Spectroscopy,Gu2026Operator}, its modification by surrounding matter can reveal dark-matter halos~\cite{LiangM2026Ringdown}, and such tests complement electromagnetic probes of black-hole spacetimes such as their images~\cite{Zeng2025Holographic}.

\begin{figure}[t!]
  \centering
  \includegraphics[width=\textwidth]{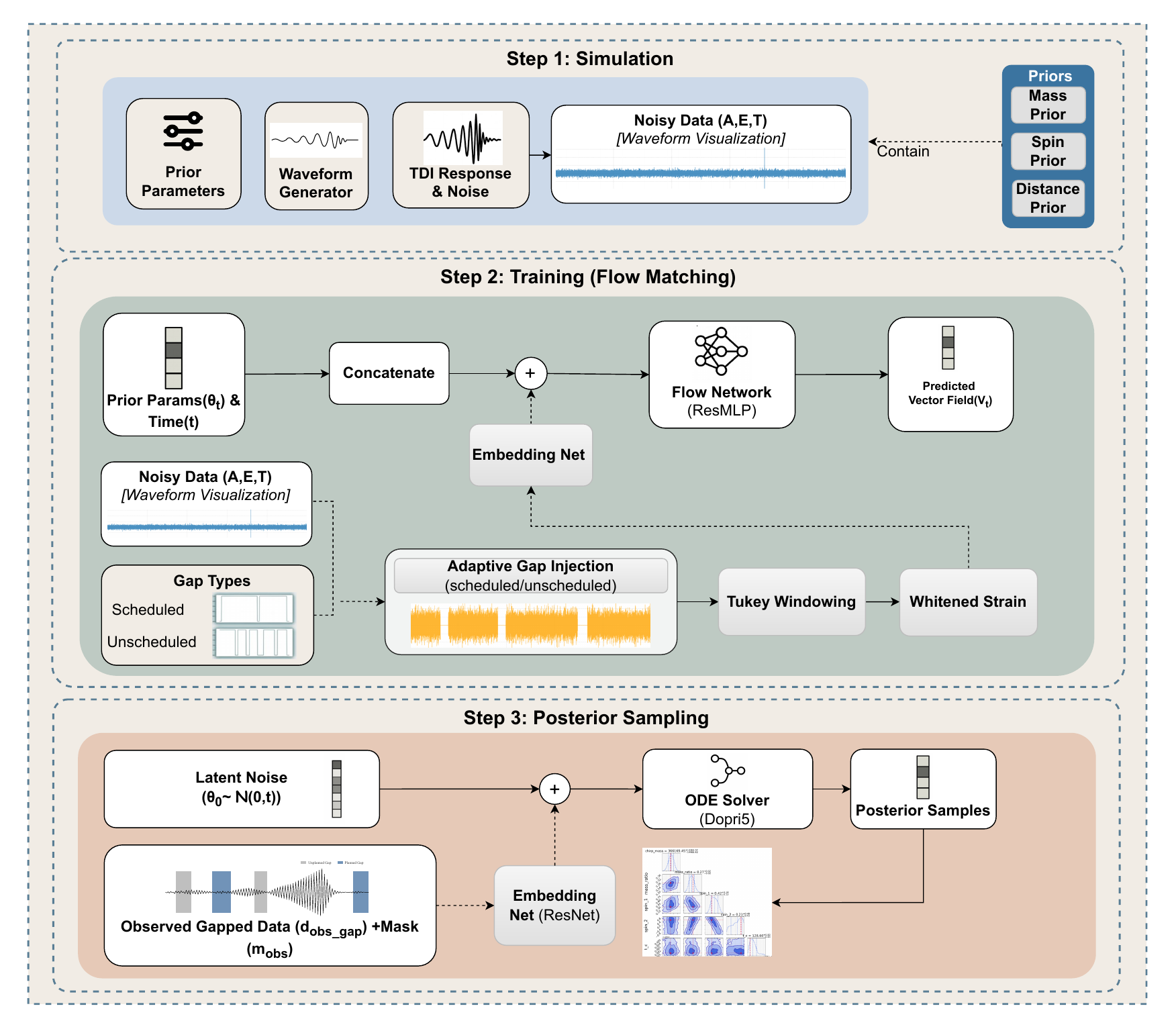}
  \caption{Overview of GFMPE for gapped observations by a space-based detector. In step 1, source parameters drawn from the prior determine the waveform; we apply the detector response and add instrumental noise to obtain the $A$, $E$, and $T$ time-delay interferometry channels. In step 2, we apply scheduled and unscheduled gaps, taper each observed segment with a Tukey window, and pseudo-whiten the resulting spectra. A residual multilayer perceptron (ResMLP) combines the observation embedding with the current parameter state and flow time to predict the velocity field. In step 3, the same encoder processes a fixed observation, and an adaptive Runge--Kutta solver (Dopri5) transports standard Gaussian draws into joint posterior samples. Figure~\ref{fig:framework_arch} details the channel projections used for the observation embedding and the residual blocks used to predict the velocity.}
  \label{fig:system_arch}
\end{figure}

These detectors will not observe continuously. Antenna repointing, orbit corrections, and unscheduled instrument interruptions will leave gaps in the data~\cite{Baghi2019Gaps,Dey2021Gaps}, and mission studies have compared the science return of continuous observing with that of a 75\% duty cycle~\cite{AmaroSeoane2022Duration}. For an SMBHB the consequences depend on when a gap occurs, because the signal is strongly concentrated in time: as the orbit shrinks, the frequency of the dominant harmonic sweeps into the band where the detector is most sensitive, and a binary with a detector-frame total mass of $\sim10^6\,M_\odot$ accumulates most of its SNR in the final hours before coalescence and during merger and ringdown. A gap that overlaps coalescence removes most of the information~\cite{Dey2021Gaps,Mao2024LISAgap}, whereas gaps elsewhere remove very little signal.

Gaps far from coalescence nevertheless matter for inference, because a loud source turns a small mismatch into a large bias. A likelihood that ignores the gaps compares the data, which vanish within the gaps, with a template that does not. The difference, $\delta h=(1-w)h$ for an observing window $w$, acts as a waveform modeling error, and such errors displace the inferred parameters by $\Delta\theta^i\simeq-(\Gamma^{-1})^{ij}\langle\partial_j h|\delta h\rangle$, where $\Gamma$ is the Fisher matrix and $\langle\cdot|\cdot\rangle$ the noise-weighted inner product~\cite{CutlerVallisneri2007}. The displacement does not decrease with the SNR, and it can exceed the statistical error once $\delta h$ itself has an SNR above unity. For gaps that remove a fraction $f$ of the squared SNR $\rho^2$, that SNR is about $\rho\sqrt{f}$, so even $f\sim10^{-3}$ is significant when $\rho$ is in the hundreds. Because the displacement is weighted by the inverse Fisher matrix, it is largest along the directions the data constrain least, which for merger signals are distance, inclination, and sky position. A second error remains even when the template is windowed: the window correlates frequency bins in any finite time series~\cite{Talbot2021Windows,Talbot2025Window}, and a Whittle likelihood that treats the bins of gapped data as independent produces best-fit parameters that scatter more widely than its posterior widths, so that the true parameters are excluded for most noise realizations~\cite{Burke2025Gaps}.

Existing treatments model either the missing data or the gapped likelihood, and each leaves part of the problem open. Baghi et al~\cite{Baghi2019Gaps} sampled the missing data jointly with the parameters of Galactic binaries, which adds every missing sample as an unknown; Blelly et al~\cite{Blelly2022Inpainting} used sparse inpainting, and Mao et al~\cite{Mao2024LISAgap} trained an autoencoder to fill gaps, finding that a reconstruction with high waveform overlap can still displace the parameters of a binary with a gap at merger. Tapering the gap edges reduces spectral leakage but also the recovered SNR~\cite{Wang2025TianQin,Burke2025Gaps}, and the likelihood valid for gapped data involves a dense covariance that is expensive to evaluate inside a sampler~\cite{Burke2025Gaps}. Gaps are one of several data anomalies, together with glitches and non-stationary noise, that realistic pipelines for Taiji must handle~\cite{Triangle}; deep networks have been trained to extract signals from such data~\cite{Xu2024Nonstationary}, to reconstruct transients without clean training targets~\cite{Xu2026Transients}, and to infer the parameters of massive black hole binaries robustly in the presence of glitches~\cite{Sun2026TaijiGlitch}. What remains missing for SMBHB mergers is a method that accounts for the gaps without reconstructing the missing data or evaluating a dense likelihood, and that is fast enough to analyze every event with its own gap pattern.

Simulation-based inference avoids writing down the likelihood: a network trained on simulated observations approximates the posterior directly~\cite{Green2020Flows,Dax2021GW,LiangWang2025SBIReview}. For space-based detectors, normalizing flows have been trained for massive black hole binaries, including in the presence of confusion noise~\cite{Du2024NF,Liang2024CNF,Spadaro2026LISASBI}, and machine learning now enables inference for extreme-mass-ratio inspirals~\cite{Liang2025EMRIFlow,Liang2026SpinningEMRI}. Trained networks can also guide Markov chains~\cite{Liang2025Unlocking,Liang2026FluxMC,Liang2026Exoplanet}, and amortized posteriors reweighted with the exact likelihood agree with converged chains across several fields of physics~\cite{Liang2026PhyRSI}. If the simulator applies the observing window to both signal and noise, the target of training is the posterior of the gapped measurement itself: the training signals are windowed in the same way as the data, with windows drawn from the gap model, and the training noise carries the window-induced correlations, so neither of the two errors above is built into the method. What remains is the approximation error of the trained network, which tests of posterior coverage measure. For a LISA-like chirping sinusoid with three parameters observed for three months, amortized flow-matching posteriors computed from gapped data have indeed been shown to have nominal coverage and to agree with likelihood-based benchmarks~\cite{Mao2025WaveletFMPE}.

Here we apply this idea to SMBHB mergers, which have eleven parameters and concentrate their SNR within hours of coalescence. Gap-aware flow matching posterior estimation (GFMPE) learns the joint posterior of eleven binary parameters from windowed spectra, with every training observation drawn with a random noise realization and a random window from a model of scheduled maintenance and unscheduled interruptions (figure~\ref{fig:system_arch}). We simulate a triangular constellation with the arm length and noise budget of Taiji~\cite{Hu2017Taiji,Triangle}; the approach carries over to LISA or TianQin once the simulator and the network are adapted to their response and noise, but the numbers quoted below refer to this configuration. We show that the posteriors of GFMPE have the correct coverage across 1000 simulated events. For a representative binary, GFMPE and an MCMC analysis with a gap-agnostic Whittle likelihood both recover all parameters; GFMPE, which uses the full band, measures the mass ratio and ecliptic latitude more precisely than the MCMC, which for computational economy uses only every eighth frequency bin in 0.05--5~mHz, and it reproduces the parameter degeneracies expected from the waveform. In a separate experiment, two gap-agnostic MCMC analyses of the same noise realization differ only in how much data around coalescence is protected from a gap; as the protected interval grows from 2.4 to 12~h on each side, the posteriors of the mass ratio and latitude move onto the injected values and that of the distance moves away from it, which shows how strongly a gap-agnostic analysis depends on the data next to coalescence.

Section~\ref{sec:data} describes the simulated observations and the gap model, section~\ref{sec:method} the method and the tests used to validate it, and section~\ref{sec:results} the posterior coverage across events, the comparison for a single binary, and the merger-protection experiment. Section~\ref{sec:discussion} discusses the implications and limitations. The appendices give details of the MCMC analyses, the noise model, the network and its training, the inference procedure, and the coverage test.

\section{Simulated observations} \label{sec:data}

We generate observations with \texttt{Triangle-BBH}, developed for Taiji data analysis~\cite{Triangle}: it computes the waveforms and the frequency-domain detector response with \texttt{BBHx}~\cite{Katz2020BBHx}, while the orbit and the noise spectra come from the \texttt{Triangle} simulator~\cite{Triangle}. An observation is produced in three stages: a binary is drawn from the source prior, its detector response is computed and instrumental noise is added, and the resulting time series is multiplied by an observing window, which is zero in the data gaps and tapers the edges of each observed segment (section~\ref{subsec:gaps}). During training, source parameters, noise realizations, and windows are all redrawn as the data are generated.

\subsection{Detector configuration and instrumental noise}

We compute the response of the triangular constellation on a numerically simulated Taiji orbit (\texttt{MicroSateOrbitEclipticTCB}), including the time-dependent arm lengths and the Doppler modulation produced by the orbital motion. The light travel times along the six links are 9.96--10.02~s, corresponding to arm lengths of $3.0\times10^9$~m, the Taiji design value~\cite{Hu2017Taiji}. We form second-generation time-delay interferometry (TDI) combinations~\cite{Tinto2023TDI} in the $A$, $E$, and $T$ basis~\cite{Prince2002TDI}, denote the binary signal in each channel by $h_I$, with $I\in\{A,E,T\}$, and compute the frequency-domain response following the model of Marsat et al~\cite{Marsat2021Bayesian}.

The instrumental noise consists of optical metrology noise with an amplitude spectral density of $8\,\mathrm{pm\,Hz^{-1/2}}$ and residual test-mass acceleration noise of $3\,\mathrm{fm\,s^{-2}\,Hz^{-1/2}}$, the Taiji design values; the latter is set by residual forces on the test masses, such as their coupling to fluctuating magnetic fields~\cite{Liu2026TaijiMagnetic}, and the full noise spectral models are given in appendix~\ref{app:noise}. For each channel we combine the two contributions with the TDI transfer functions and obtain the nominal one-sided power spectral density $S_I(f)$. The second-generation transfer functions vanish at multiples of $c/(4L)\simeq25$~mHz, where signal and noise are both suppressed; we exclude the bins within 0.3~mHz of 25~mHz and within 0.6~mHz of 50~mHz, as well as those below $10^{-5}$~Hz, which leaves 21\,077 of the 21\,601 bins. We generate complex Gaussian Fourier coefficients with variances set by $S_I(f)$, add the signal, and inverse transform to obtain the ungapped series $h_I(t)+n_I(t)$, to which the same observing window is applied in all three channels.

\subsection{Sources and waveforms}

We model aligned-spin binaries with the \texttt{IMRPhenomD} inspiral--merger--ringdown waveform~\cite{Husa2016PhenomD,Khan2016}, computed with \texttt{BBHx}~\cite{Katz2020BBHx}; the waveform contains only the dominant quadrupole ($\ell=|m|=2$) harmonic. The training prior is uniform in $\log_{10}(\mathcal{M}_{c,z}/M_\odot)$ on $[5.5,5.7]$ and in $\log_{10}(D_L/\mathrm{Mpc})$ on $[4,5]$, where $\mathcal{M}_{c,z}$ is the detector-frame chirp mass and $D_L$ the luminosity distance. We draw the mass ratio $q=m_2/m_1\leq1$ uniformly on $[0.1,0.9]$ and each aligned spin component uniformly on $[-0.9,0.9]$. The sky position and orientation are isotropic: the ecliptic longitude $\lambda$ is uniform on $[0,2\pi)$, and $\sin\beta$ and $\cos\iota$ are uniform on $[-1,1]$, where $\beta$ is the ecliptic latitude and $\iota$ the inclination. The coalescence phase $\varphi_c$ and polarization angle $\psi$ are uniform on $[0,2\pi)$ and $[0,\pi)$, respectively.

These priors cover detector-frame total masses of $(0.7$--$2.2)\times10^6\,M_\odot$ and distances of 10--100~Gpc, that is, redshifts $z\approx1.4$--$9.5$ for the Planck 2018 cosmology~\cite{Planck2018}. For such masses the dominant harmonic passes the innermost stable circular orbit at 2--6~mHz, and merger and ringdown radiate in the most sensitive part of the band. Each observation spans five days sampled every 10~s; it starts four days before a reference epoch and ends one day after it, an interval that contains almost all of the SNR of such binaries (section~\ref{subsec:gaps}). The coalescence time $t_c$ is drawn within $\pm0.005$~d ($\pm7$~min) of the reference epoch, which assumes that a preceding search has localized the merger, as in schemes that predict the coalescence from the inspiral~\cite{Deng2025MergerProtection}.

\subsection{Data gaps and observing windows} \label{subsec:gaps}

We describe raw data availability by the binary mask
\begin{equation}
 W_{\mathrm{raw}}(t)=W_{\mathrm{sched}}(t)\,W_{\mathrm{unsched}}(t),
\end{equation}
where a value of one denotes an available sample. We model both scheduled maintenance and unscheduled interruptions, following earlier studies of gaps in LISA observations~\cite{Dey2021Gaps}. Scheduled maintenance removes 3.5~h of data after each five-day stretch of availability, with a random offset for the first interruption. Following Mao et al~\cite{Mao2024LISAgap}, we draw the available time between unscheduled gaps from an exponential distribution with a rate of $0.75\,\mathrm{day}^{-1}$, that is, a mean of 32~h, and the gap duration uniformly between 4 and 8~h. A sample is lost if either type of interruption occurs there.

The placement of a gap relative to coalescence matters for parameter recovery~\cite{Dey2021Gaps}, motivating proposals to protect observations around a predicted merger~\cite{Mao2024LISAgap}; Deng et al~\cite{Deng2025MergerProtection} proposed using the inspiral signal to estimate the coalescence time and trigger a protected observing period, and deep networks can predict the merger time from the denoised inspiral~\cite{Xu2025MergerTime}. In training we keep all data within $\pm0.6$~d ($\pm14.4$~h) of the reference epoch. Over $2\times10^4$ draws, the resulting duty cycle has a mean of 86.5\% and 5th--95th percentiles of 75\%--97\%, with 3.2 gaps per segment on average; without the protection the mean duty cycle would be 82\%. In the merger-protection experiment of section~\ref{subsec:protection}, we instead select a raw gap containing the injected $t_c$ and study protection half-widths of 0.1 and 0.5~d about $t_c$, defined in equation~(\ref{eq:merger_protection}).

\begin{figure}[t]
  \centering
  \includegraphics[width=0.62\textwidth]{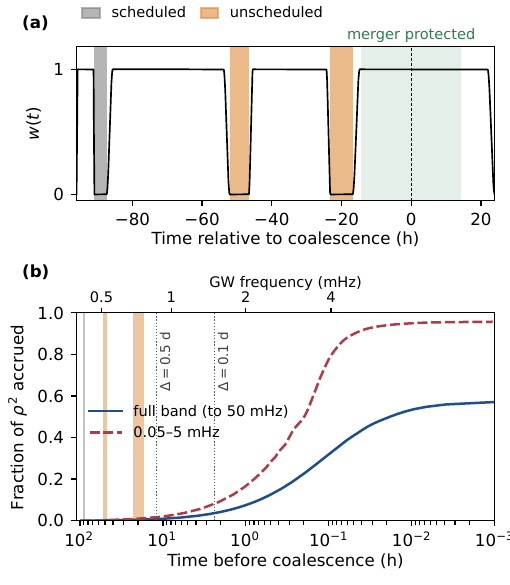}
  \caption{Observing window and accumulation of the SNR for the realization analyzed in section~\ref{subsec:single}. (a)~Tapered window $w(t)$; gray and orange bands mark the scheduled and unscheduled gaps (duty cycle 87.2\%), and the green band the interval of $\pm0.6$~d around the reference epoch that is protected in training. (b)~Fraction of the optimal $\rho^2$ of the ungapped signal accrued before a given time to coalescence, for all retained frequency bins (solid) and for 0.05--5~mHz (dashed), the band used by the MCMC analyses (appendix~\ref{app:mcmc_comparison}). The remaining 43\% of the full-band $\rho^2$ accrues after $t_c$, during merger and ringdown. Shaded bands repeat the gaps of (a), dotted lines mark the protection half-widths of section~\ref{subsec:protection}, and the top axis gives the frequency of the dominant harmonic.}
  \label{fig:gap_sim}
\end{figure}

We use $W(t)$ for the final binary availability mask and $w(t)$ for the effective window obtained by tapering each contiguous stretch of available samples (figure~\ref{fig:gap_sim}(a)). The duty cycle is the fraction of samples with $W(t)=1$. The tapered window multiplies both the signal and the noise; section~\ref{subsec:gapped_input} describes how the windowed data are converted into the spectral input for inference.

Figure~\ref{fig:gap_sim} shows why the position of a gap matters physically. The ungapped signal of the binary analyzed in section~\ref{subsec:single} has an optimal SNR of $\rho=547$, where $\rho^2=4\Delta f\sum_{I,k}|\tilde h_{I}(f_k)|^2/S_I(f_k)$ sums over channels and retained bins. Only 0.3\% of $\rho^2$ accrues more than one day before coalescence, whereas 96\% accrues within $\pm2.4$~h of $t_c$, and 43\% after $t_c$, during merger and ringdown (figure~\ref{fig:gap_sim}(b)). The three gaps of this realization fall 17--91~h before coalescence, while the dominant harmonic is at 0.4--0.8~mHz, and together they remove only $f=0.26\%$ of $\rho^2$. For a likelihood that ignores the window, however, they constitute a template error $\delta h=(1-w)h$ with an SNR of 26.5, concentrated at 0.5--0.8~mHz where the gaps fall; the gaps themselves, without tapering, would account for 24.2. Gaps far from merger are thus negligible for detection but not for parameter estimation. The information below 5~mHz, which comes from the late inspiral, accrues more gradually: 92\% of it lies within $\pm2.4$~h of $t_c$, and 98\% within $\pm12$~h.

\section{Gap-aware flow matching posterior estimation} \label{sec:method}

We infer the joint distribution of eleven source parameters,
\begin{equation}
\label{eq:theta}
\boldsymbol{\theta} =
(\mathcal{M}_{c,z},q,\chi_{1z},\chi_{2z},t_c,\varphi_c,
 D_L,\iota,\lambda,\beta,\psi),
\end{equation}
from a gapped observation $\mathbf{x}$ of a coalescing SMBHB. Here $\chi_{1z}$ and $\chi_{2z}$ are the aligned spin components. The first four parameters are intrinsic and fix the phase evolution of the binary; the others specify when and where the binary is observed and how it is oriented. GFMPE approximates $p(\boldsymbol{\theta}\mid\mathbf{x})$ under the source prior, the instrumental noise model, and the distribution of observing windows specified in section~\ref{sec:data}.

\subsection{Constructing the input from a gapped observation}
\label{subsec:gapped_input}

For each TDI channel $I$, let $h_I(t;\boldsymbol{\theta})$ be the detector response and $n_I(t)$ the instrumental noise. The binary mask $W(t)$ identifies contiguous stretches of observed data. Applying a Tukey taper with shape parameter $\alpha=0.1$ to each stretch gives an effective window $w(t)$ that vanishes in the gaps, and the tapered channel data are
\begin{equation}
 d_I(t)=w(t)\big[h_I(t;\boldsymbol{\theta})+n_I(t)\big].
\end{equation}
The window acts on both signal and noise. Multiplication by $w(t)$ in the time domain convolves the spectrum with the Fourier transform of the window, so distinct frequency bins become correlated even for stationary instrumental noise~\cite{Talbot2021Windows}. We Fourier transform the tapered data, retain the 21\,077 analysis bins, and divide each coefficient by the expected noise amplitude $[T_{\rm obs}S_I(f_k)/4]^{1/2}$ (appendix~\ref{app:noise}). After this rescaling an ungapped noise coefficient has unit variance in each of its real and imaginary parts, and the squared modulus of the rescaled signal is its contribution to $\rho^2$ in that bin. We call the operation pseudo-whitening because the correlations between bins induced by the window persist.

We retain the real and imaginary parts of all three channel spectra, so a single observation is a real tensor $\mathbf{x}\in\mathbb{R}^{3\times 2\times N_f}$ with $N_f=21\,077$. Keeping the phase preserves the information on $t_c$ and $\varphi_c$ as well as the imprint of the window on the spectrum. The mask is not supplied separately: because the data vanish within the gaps, the window is largely encoded in $\mathbf{x}$ itself. The target posterior nevertheless depends on the distribution of windows used to generate the training observations.

\subsection{Conditional flow matching and network training}

We use the conditional flow matching objective of Lipman et al~\cite{Lipman2023FlowMatching} in the posterior-estimation formulation of Wildberger et al~\cite{Wildberger2023FMPE}, which has since been applied to pulsar timing arrays~\cite{Liang2026PTA}, exoplanet orbits~\cite{Liang2026Exoplanet}, and multimodal simulation-based inference~\cite{Qin2026FUSE}. Each training pair consists of a source drawn from the prior and an observation generated as in section~\ref{sec:data}, with the noise and the window redrawn for every pair. We standardize each component of $\boldsymbol{\theta}$ in equation~(\ref{eq:theta}), which is linear in $\mathcal{M}_{c,z}$, $D_L$, $\iota$, and $\beta$, with its prior mean and standard deviation and denote the result by $\mathbf{y}$. For each pair $(\mathbf{y},\mathbf{x})$ we draw $\boldsymbol{\epsilon}\sim\mathcal{N}(\mathbf{0},\mathbf{I}_{11})$ and a flow time $\tau\sim\mathcal{U}(0,1)$; $\tau$ labels the transport from the Gaussian to the posterior and is distinct from the observation time $t$. With terminal noise scale $\sigma_{\min}=0$, the training path and its velocity are
\begin{align}
 \mathbf{z}_{\tau} &= (1-\tau)\boldsymbol{\epsilon}+\tau\mathbf{y},\\
 \frac{\mathrm{d}\mathbf{z}_{\tau}}{\mathrm{d}\tau}
 &= \mathbf{y}-\boldsymbol{\epsilon}.
\end{align}

\begin{figure}[t!]
  \centering
  \includegraphics[width=\textwidth]{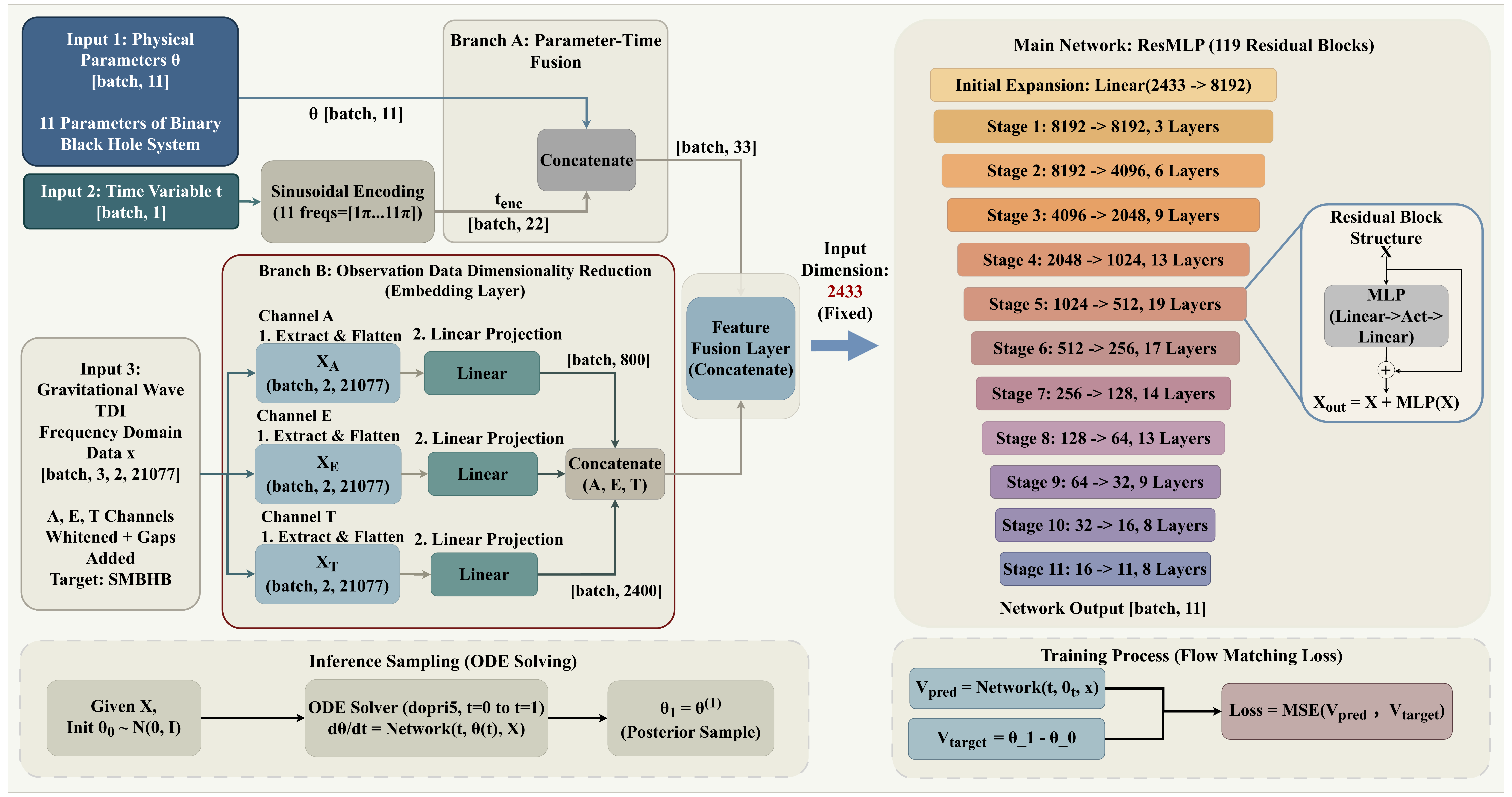}
  \caption{Architecture of the GFMPE velocity network. Branch A concatenates the 11-dimensional parameter state with 22 sinusoidal features of the flow time. In branch B, the real and imaginary parts of the $21\,077$ retained frequency bins are flattened within each of the $A$, $E$, and $T$ channels and linearly projected to 800 features per channel. Concatenating the two branches gives $33+2400=2433$ inputs to the ResMLP. An initial linear layer expands this vector to $8192$ features; the network then applies 119 residual blocks across 11 stages and outputs the 11 components of the flow velocity.}
  \label{fig:framework_arch}
\end{figure}

The network in figure~\ref{fig:framework_arch} consists of a spectral encoder and a conditional velocity field. The encoder projects the real and imaginary spectral components of each channel linearly onto 800 features and concatenates the three channels into an observation vector $\mathbf{c}=E_\eta(\mathbf{x})$. A residual multilayer perceptron (ResMLP) takes $\mathbf{c}$, the current state $\mathbf{z}_\tau$, and a sinusoidal encoding of $\tau$ as inputs and returns an eleven-dimensional velocity. We train the encoder and the velocity network jointly by minimizing
\begin{equation}
\begin{split}
 \mathcal{L}(\eta,\phi) = \mathbb{E}\Big[
 \big\| &\mathbf{v}_{\phi}\big(\mathbf{z}_{\tau},\tau;E_{\eta}(\mathbf{x})\big)\\
        &-(\mathbf{y}-\boldsymbol{\epsilon})\big\|_2^2\Big],
\end{split}
\end{equation}
where the expectation runs over simulated pairs, Gaussian initial states, and flow times. The same loss decides which spectral features the encoder retains and how samples are transported in the joint parameter space, so the posterior can represent correlated parameters, such as mass ratio and spins or distance and inclination, without assuming a parametric form.

The same construction explains why the learned posterior is free of the gap-induced errors described in section~\ref{sec:intro}. The flow-matching loss is minimized by the velocity field that transports the Gaussian into the true posterior of the simulated measurement~\cite{Lipman2023FlowMatching,Wildberger2023FMPE}. Since the training observations are windowed in the same way as the data, with windows drawn from the gap model, a perfectly trained network implicitly uses the exact likelihood of gapped data, including the window-induced correlations, and makes no template error. What remains is the approximation error of a finite network trained on finite simulations, which the calibration test of section~\ref{subsec:calibration} measures.

\subsection{Joint posterior sampling for an individual event}

For a new observation we use the training channel order, frequency selection, and pseudo-whitening to construct $\mathbf{x}_{\mathrm{obs}}$. We hold $\mathbf{c}_{\mathrm{obs}}=E_\eta(\mathbf{x}_{\mathrm{obs}})$ fixed, draw an independent initial state $\mathbf{z}(0)\sim\mathcal{N}(\mathbf{0},\mathbf{I}_{11})$ for each sample, and solve
\begin{equation}
 \frac{\mathrm{d}\mathbf{z}}{\mathrm{d}\tau}
 =\mathbf{v}_{\phi}\big(\mathbf{z},\tau;\mathbf{c}_{\mathrm{obs}}\big),
 \qquad 0\leq\tau\leq 1,
\end{equation}
with an adaptive Dormand--Prince integrator~\cite{DormandPrince1980}. We transform the terminal states back to physical units with the means and standard deviations used in training. Each terminal state is a complete set of binary parameters, so the ensemble gives both marginal credible intervals and joint constraints on correlated parameters. Inference for an additional event thus requires only preprocessing its observation and integrating the learned velocity field.

\subsection{Calibration, injection recovery, and merger protection} \label{subsec:validation}

We validate GFMPE in three ways. First, we assess calibration across simulated events, that is, whether the posterior credible intervals have their nominal coverage. For each event and each parameter we compute the fraction of posterior draws below the injected value. When test events follow the assumed source prior and observation model, these percentiles are uniformly distributed for calibrated marginal posteriors~\cite{Cook2006Quantiles}. We compare their empirical cumulative distribution with the uniform one in a probability--probability (P--P) plot and quantify departures with the Kolmogorov--Smirnov statistic (appendix~\ref{app:calibration}). Veitch et al~\cite{Veitch2015LALInference} used repeated injections of this kind to test the coverage of compact-binary parameter estimates.

Second, we compare GFMPE with an ensemble MCMC analysis of a representative injection. The MCMC uses a frequency-domain Whittle likelihood~\cite{Whittle1953Stationary} that weights each frequency bin by the nominal noise spectrum and compares the gapped data with the unwindowed signal, so it ignores both the window and the correlations it induces between bins (appendix~\ref{app:mcmc_comparison}). To keep the cost of its $5\times10^7$ likelihood evaluations manageable, it uses every eighth frequency bin between 0.05 and 5~mHz. These 268 bins carry 5.6\% of $\rho^2$, an SNR of 130, and exclude the merger and ringdown; on them the template error of section~\ref{subsec:gaps} has an SNR of 9.4. Its walkers start close to the injection, and its two temperatures do not connect the separated $(\varphi_c,\psi)$ modes, so it samples a single mode (appendix~\ref{app:mcmc_comparison}). We express both sample sets and the injection in the same coordinates and report, for each parameter, the posterior median, the interval between the 16th and 84th percentiles, and the offset of the injected value from the median in units of the distance from the median to the 16th or 84th percentile on the side of the injection, which for a Gaussian marginal is the number of standard deviations.

Third, we use paired MCMC runs with the same sampler and likelihood (appendix~\ref{app:mcmc_comparison}) to isolate the effect of the data around coalescence. We start from a raw availability mask $W_{\mathrm{raw}}(t)$ whose gap contains the injected $t_c$, fix the source, waveform, and noise realization, and vary the protection half-width $\Delta$. Before tapering, the protected mask is
\begin{equation}
 \label{eq:merger_protection}
 W_{\Delta}(t)=
 \begin{cases}
  1, & |t-t_c|\leq\Delta,\\
  W_{\mathrm{raw}}(t), & |t-t_c|>\Delta .
 \end{cases}
\end{equation}
The settings $\Delta=0.1$ and $0.5$~d retain data for 2.4 and 12~h on each side of $t_c$. Both preserve coalescence, so their comparison measures the incremental effect of extending the protected window for this event. We examine both median offsets and interval widths, because a tighter constraint can still be displaced from the injection.

\section{Results} \label{sec:results}

\subsection{Posterior coverage across events} \label{subsec:calibration}

\begin{figure}[t]
  \centering
  \includegraphics[width=0.62\textwidth]{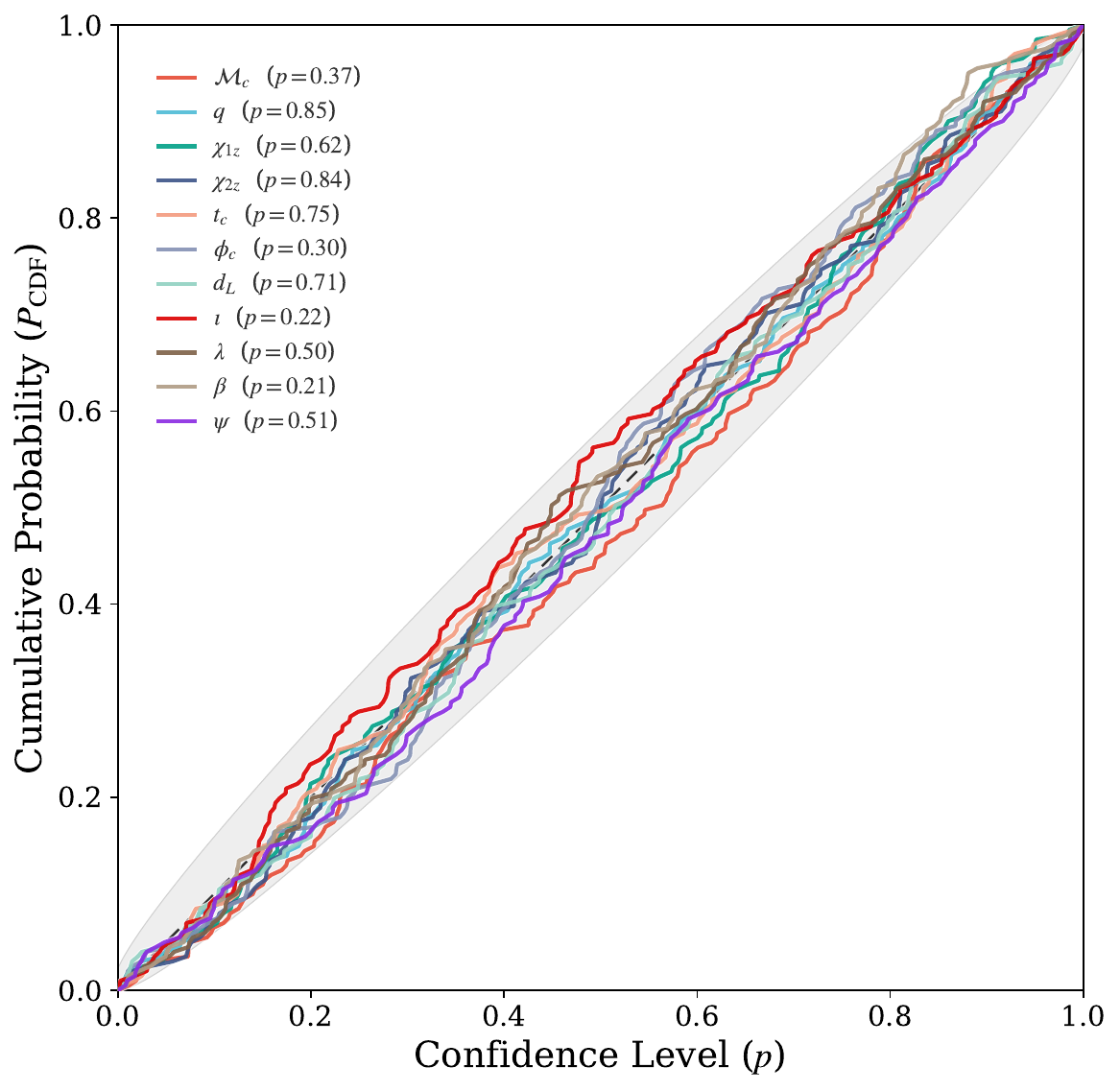}
  \caption{Calibration of GFMPE over 1000 simulated events. Each curve is the empirical cumulative distribution of the percentile of the injected value within its marginal posterior. The diagonal corresponds to ideal calibration, and the gray band is the $3\sigma$ range expected for a uniform distribution. The legend gives the Kolmogorov--Smirnov $p$-values, which lie between 0.21 and 0.85.}
  \label{fig:pp_plot}
\end{figure}

A posterior is useful for astrophysics only if its credible intervals contain the true parameters at the stated rate. We test this with 1000 simulated events drawn from the training prior, each with its own noise realization and window. The P--P curves of all eleven parameters follow the diagonal within the $3\sigma$ band (figure~\ref{fig:pp_plot}), and the Kolmogorov--Smirnov test gives $p$-values between 0.21 (ecliptic latitude) and 0.85 (mass ratio). Calibration holds both for the intrinsic parameters, which are fixed by the phase evolution, and for the extrinsic parameters, whose posteriors can be multimodal (section~\ref{subsec:single}). Calibration is a property of the population and does not guarantee accuracy for every event, so we next examine one binary in detail.

\subsection{Posterior of a single binary} \label{subsec:single}

The binary of table~\ref{table:injection} has detector-frame component masses of $6.9\times10^5$ and $3.0\times10^5\,M_\odot$ ($\mathcal{M}_{c,z}=3.9\times10^5\,M_\odot$, $q=0.43$), a nearly vanishing effective spin $\chi_{\rm eff}=(m_1\chi_{1z}+m_2\chi_{2z})/(m_1+m_2)=0.01$, and $D_L=76$~Gpc. For the Planck 2018 cosmology this distance corresponds to $z\approx7.5$ and a source-frame total mass of $1.2\times10^5\,M_\odot$, a binary of the kind that probes black hole seeds within the first billion years. Its dominant harmonic reaches the innermost stable circular orbit near 4.5~mHz, and 55\% of $\rho^2$ lies above 5~mHz.

Table~\ref{table:injection} compares GFMPE with the MCMC. Both recover the binary: every injected value lies within two standard deviations of the median, so neither posterior is distorted. For calibrated posteriors about a third of the parameters of a single event lie more than one standard deviation from the injection; this holds for two of the nine GFMPE parameters with unimodal marginals and for four of the eleven MCMC parameters. The largest offset is 1.2 standard deviations for GFMPE, in chirp mass, and 1.9 for the MCMC, in coalescence time. The two analyses use independent noise realizations of the same source and window, so the interval widths compare the information each extracts, whereas the offsets of individual medians describe only this realization.

\begin{table}[t]
    \setlength{\tabcolsep}{0pt}
    \caption{Injected parameters and marginal posteriors for the binary of section~\ref{subsec:single} ($\rho=547$, duty cycle 87.2\%). Entries are medians with distances to the 16th and 84th percentiles. Both columns are computed from the posterior draws shown in figures~\ref{fig:GFMPE_corner} and~\ref{fig:mcmc_corner}: 4096 GFMPE draws and $2\,355\,200$ cold-chain MCMC draws. The two analyses use independent noise realizations of the same source and window, and the MCMC uses a gap-agnostic Whittle likelihood on every eighth bin in 0.05--5~mHz (appendix~\ref{app:mcmc_comparison}). Mass and distance are reported in base-ten logarithms. The Offset columns give the distance between the injected value and the median in units of the half-width of the central interval on the side of the injection, the offset in standard deviations for a Gaussian marginal. $^\dagger$The GFMPE marginals of $\varphi_c$ and $\psi$ contain the four equivalent modes of section~\ref{subsec:single}: the central interval of the nearly flat $\varphi_c$ marginal excludes values near 0 and $2\pi$ by construction, and that of the bimodal $\psi$ marginal spans both peaks. The injection lies on one of the modes, so these offsets do not measure a displacement of the posterior.}
    \footnotesize
    \label{table:injection}
    \centering
    \renewcommand{\arraystretch}{1.5}
    \begin{tabular*}{\textwidth}{@{\extracolsep{\fill}}cccccc}
        \toprule
        \textbf{Parameter} & \textbf{Injected} & \textbf{GFMPE} & \textbf{Offset} & \textbf{MCMC} & \textbf{Offset} \\
        \midrule
        $\log_{10}(\mathcal{M}_{c,z}/M_\odot)$ & $5.58832$ & $5.58583_{-0.00206}^{+0.00200}$ & $1.24\sigma$ & $5.58808_{-0.00059}^{+0.00078}$ & $0.31\sigma$ \\
        $q$ & $0.4297$ & $0.422_{-0.025}^{+0.028}$ & $0.29\sigma$ & $0.529_{-0.110}^{+0.146}$ & $0.90\sigma$ \\
        $\chi_{1z}$ & $0.1249$ & $0.049_{-0.194}^{+0.167}$ & $0.46\sigma$ & $-0.040_{-0.278}^{+0.231}$ & $0.71\sigma$ \\
        $\chi_{2z}$ & $-0.2586$ & $-0.103_{-0.463}^{+0.483}$ & $0.34\sigma$ & $0.054_{-0.573}^{+0.526}$ & $0.54\sigma$ \\
        $t_c$ [d] & $128.601549$ & $128.60115_{-0.00032}^{+0.00035}$ & $1.13\sigma$ & $128.60046_{-0.00054}^{+0.00057}$ & $1.90\sigma$ \\
        $\varphi_c$ [rad] & $0.6808$ & $3.110_{-2.079}^{+2.188}$ & $1.17\sigma^{\dagger}$ & $0.740_{-0.449}^{+0.639}$ & $0.13\sigma$ \\
        $\log_{10}(D_L/\mathrm{Mpc})$ & $4.8832$ & $4.9336_{-0.0648}^{+0.0499}$ & $0.78\sigma$ & $4.9600_{-0.0716}^{+0.0304}$ & $1.07\sigma$ \\
        $\iota$ [rad] & $2.3489$ & $2.423_{-0.104}^{+0.111}$ & $0.71\sigma$ & $2.458_{-0.116}^{+0.102}$ & $0.94\sigma$ \\
        $\lambda$ [rad] & $5.7551$ & $5.846_{-0.099}^{+0.088}$ & $0.92\sigma$ & $5.864_{-0.107}^{+0.110}$ & $1.02\sigma$ \\
        $\beta$ [rad] & $0.9015$ & $0.829_{-0.077}^{+0.079}$ & $0.91\sigma$ & $0.536_{-0.157}^{+0.211}$ & $1.73\sigma$ \\
        $\psi$ [rad] & $0.9227$ & $1.307_{-0.555}^{+1.135}$ & $0.69\sigma^{\dagger}$ & $0.839_{-0.546}^{+0.488}$ & $0.17\sigma$ \\
        \bottomrule
    \end{tabular*}
\end{table}

\begin{figure}[t!]
  \centering
  \includegraphics[width=0.9\textwidth]{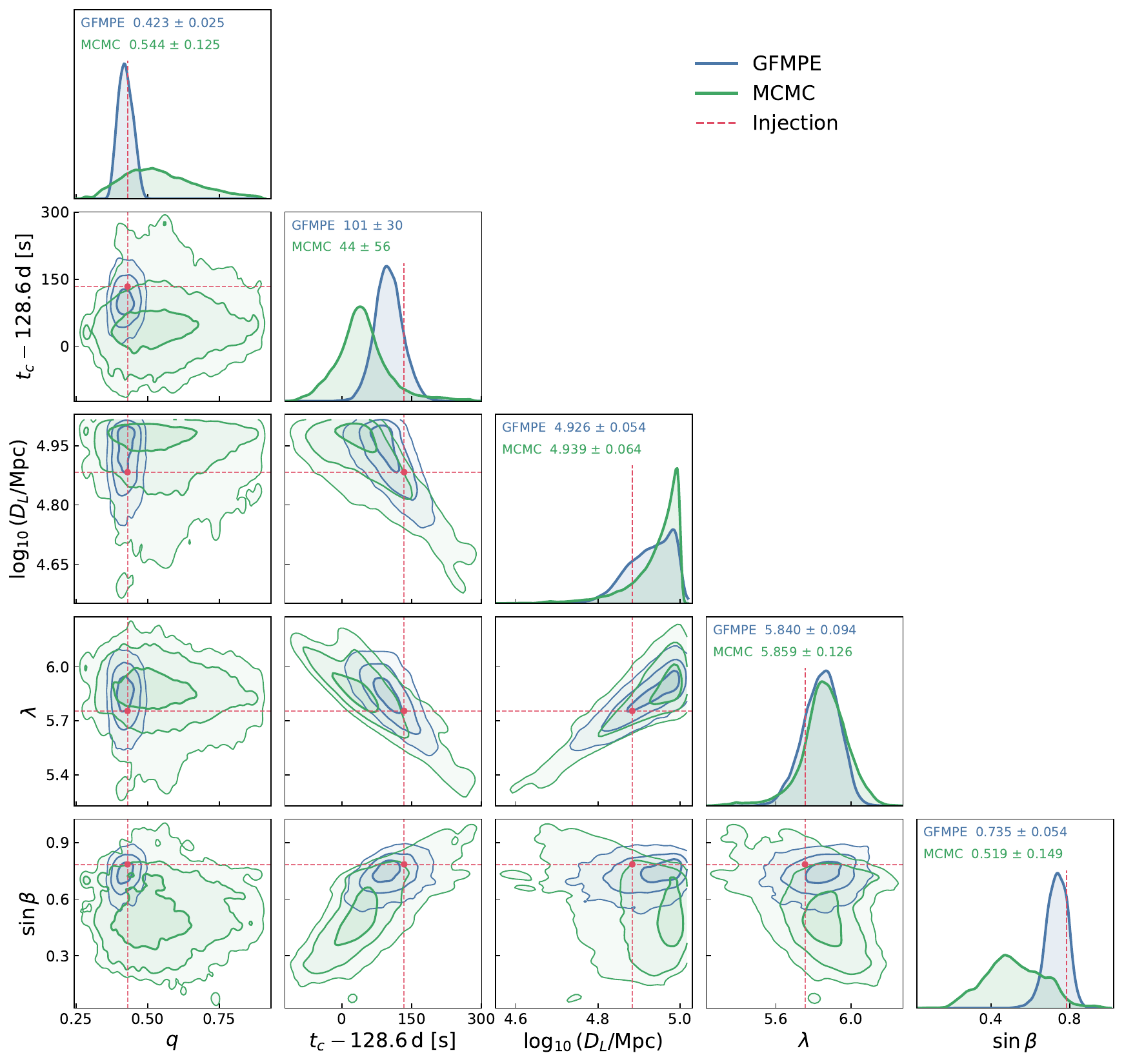}
  \caption{Parameters of the binary in table~\ref{table:injection} for which GFMPE (blue) is more precise than the MCMC (green) or, in this realization, closer to the injection, drawn from the same posterior samples as the table: mass ratio, coalescence time relative to 128.6~d, distance, and sky position. Red dashed lines mark the injection, and the diagonal annotations give means and standard deviations. Using the merger and ringdown, GFMPE constrains $q$ and $\beta$ 4.9 and 2.4 times more tightly. The MCMC, which ignores the window and uses only every eighth bin in 0.05--5~mHz (appendix~\ref{app:mcmc_comparison}), is offset along the correlated $t_c$--$\lambda$--$\sin\beta$ direction set by the R\o mer delay. The chirp mass, which the MCMC measures more precisely, and the remaining parameters appear in table~\ref{table:injection} and figures~\ref{fig:mcmc_corner} and~\ref{fig:GFMPE_corner}.}
  \label{fig:comparison_corner}
\end{figure}

\begin{figure}[t]
  \centering
  \includegraphics[width=\textwidth]{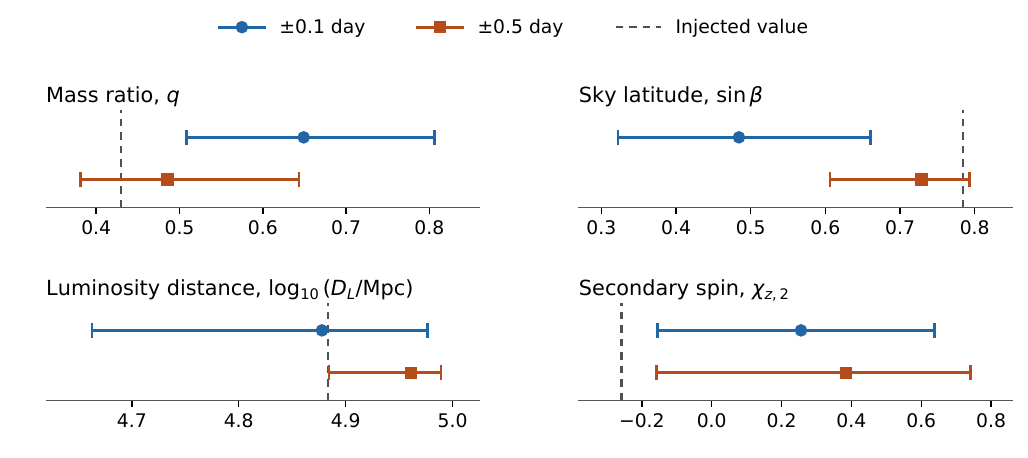}
  \caption{Effect of the protection half-width on four MCMC marginals for the same merger. Blue circles and orange squares show the posterior medians for $\Delta=0.1$ and $0.5$~d, respectively; bars span the 16th to 84th percentiles, and the dashed line in each panel marks the injection. Percentiles are computed from the cold-chain draws of each run. Both runs share the noise realization and use the sampler and gap-agnostic likelihood of the main analysis (appendix~\ref{app:mcmc_comparison}).}
  \label{fig:merger_protection}
\end{figure}

The offsets that remain follow the physics of the measurement. The two largest MCMC offsets, 1.9 standard deviations in coalescence time and 1.7 in latitude, are not independent. The coalescence time, referred to the solar-system barycenter, is tied to the sky position through the R\o mer delay of up to 500~s, and the latitude offset of 0.37~rad changes this delay by up to about 120~s, the same order as the 94~s offset in coalescence time. The two offsets are therefore a single displacement of the sky position (figure~\ref{fig:comparison_corner}), a direction the data constrain weakly: the sky position is fixed by the time- and frequency-dependent response of the moving constellation, which is most informative near merger~\cite{Marsat2021Bayesian}. Distance trades off against inclination, because for a quadrupole-only signal both enter mainly through the polarization amplitudes, proportional to $(1+\cos^2\iota)/(2D_L)$ and $\cos\iota/D_L$; both posteriors extend along this degeneracy toward the prior boundary at 100~Gpc, and the MCMC distance posterior piles up against it. These weakly constrained directions are those along which a mismodeled likelihood first displaces a posterior (section~\ref{sec:intro}), and the MCMC likelihood is mismodeled: it ignores the window, so on its 268 bins it carries a template error with an SNR of 9.4 (section~\ref{subsec:validation}). For gaps this far from merger the resulting offsets stay below two standard deviations, which for a single noise realization cannot be separated from noise; quantifying the bias, or the excess scatter of a diagonal Whittle likelihood~\cite{Burke2025Gaps}, requires repeated injections. GFMPE, whose likelihood is learned with the window included, contains the injected distance and sky position within one standard deviation; its largest offset, 1.2 standard deviations, is in chirp mass, and its coalescence phase has the multimodal marginal discussed below.

Where the information is plentiful, GFMPE is also more precise. Mass ratio and spins enter the inspiral phase at post-Newtonian orders beyond the chirp mass and are partially degenerate~\cite{Baird2013Degeneracy}. GFMPE recovers this structure, with $q$ anticorrelated with $\chi_{1z}$, correlated with $\chi_{2z}$, and the two spins strongly anticorrelated (figure~\ref{fig:GFMPE_corner}). Its interval, $q=0.422^{+0.028}_{-0.025}$, is 4.9 times narrower than that of the MCMC, $0.529^{+0.146}_{-0.110}$, and both contain the injected 0.430 (figure~\ref{fig:comparison_corner}). The gain comes from data the MCMC does not use. The merger and ringdown, which put 55\% of $\rho^2$ above 5~mHz, depend on the total mass and the remnant spin and constrain the mass--spin degeneracy along a different direction from the inspiral~\cite{Baird2013Degeneracy}; GFMPE uses all retained bins up to 50~mHz, whereas the MCMC uses 268 bins below 5~mHz that carry 5.6\% of $\rho^2$. The same high-frequency data sharpen the sky position, which is encoded in the frequency-dependent response near merger~\cite{Marsat2021Bayesian}: the GFMPE latitude interval is 2.4 times narrower than that of the MCMC. These ratios refer to the two analyses as run (appendix~\ref{app:mcmc_comparison}). The chirp mass is the exception. It fixes the leading-order phase evolution and is measured from the phase coherence of the roughly 220 gravitational-wave cycles between the start of the segment and merger, which makes it the best-measured intrinsic parameter: the GFMPE interval is $\pm0.47\%$, and the MCMC interval is three times narrower even though it uses only every eighth bin of the inspiral band. The GFMPE posterior is wider rather than displaced, with the injection 1.2 standard deviations from its median; the larger width likely reflects the finite resolution of the amortized estimator, a known limitation that importance sampling with the exact likelihood removes~\cite{Dax2023ImportanceSampling,Mao2025WaveletFMPE}.

The coalescence phase and polarization angle show a degeneracy that is exact for the quadrupole harmonic. The harmonic depends on the coalescence phase through $2\varphi_c$, and the polarization angle rotates the two polarizations by $2\psi$. The signal is therefore unchanged under $\varphi_c\to\varphi_c+\pi$ and under the joint shift $(\varphi_c,\psi)\to(\varphi_c+\pi/2,\psi+\pi/2)$, each half of which reverses the sign of both polarizations. Within the prior ranges the posterior thus has four equivalent modes, a reflection of the strong extrinsic degeneracies of quadrupole-only signals~\cite{Marsat2021Bayesian}. GFMPE recovers them: the $\psi$ marginal is bimodal, with peaks at the injection and $\pi/2$ above it, and the $\varphi_c$ marginal is nearly flat over $[0,2\pi)$ (figure~\ref{fig:GFMPE_corner}). The MCMC samples a single mode, so its narrow $\varphi_c$ interval in table~\ref{table:injection} reflects the mode it explores rather than additional information.

\subsection{Effect of the merger-protection window} \label{subsec:protection}

Figure~\ref{fig:merger_protection} shows four marginal posteriors from the paired MCMC experiment defined by equation~(\ref{eq:merger_protection}), for the source of table~\ref{table:injection}. The two runs share the raw gap mask and the noise realization, and both use a likelihood that ignores the window (appendix~\ref{app:mcmc_comparison}), so whatever part of the raw gap remains unprotected enters as a template error. With $\Delta=0.1$~d the unprotected part removes inspiral data more than 2.4~h before coalescence; in the band of these runs such data carry up to 6\% of the in-band $\rho^2$ (figure~\ref{fig:gap_sim}(b)); on the 268 bins of the MCMC, where $\rho=130$, losing all of them would make a template error with an SNR of about 30. Widening the protection to $\Delta=0.5$~d restores these data and removes most of the error.

The mass-ratio median moves from $q=0.65$ to $0.49$ as the window widens. The injected value, $q=0.430$, falls outside the central 68\% interval $[0.51,0.81]$ for the narrower window and inside $[0.38,0.64]$ for the wider one. Ecliptic latitude changes similarly: the median of $\sin\beta$ moves from $0.48$ to $0.73$, and its interval contracts from $[0.32,0.66]$ to $[0.61,0.79]$, which includes the injected value of $0.784$. Because the two runs share the noise realization, the shift cannot come from a different noise draw; it is the response of the posterior to restoring the data near coalescence, which removes the template error estimated above. Restoring these data also adds information, so the shift measures the combined effect of the added data and the removed template error.

For luminosity distance, the width of the central interval in $\log_{10}(D_L/\mathrm{Mpc})$ decreases from $0.31$ to $0.10$~dex, but its median moves from $4.88$ to $4.96$, farther from the injection at $4.883$ and toward the prior boundary, consistent with the template error of the remaining gaps acting along the distance--inclination degeneracy. The secondary spin $\chi_{2z}$ remains weakly constrained; its intervals, $[-0.16,0.64]$ and $[-0.16,0.74]$, both exclude the injection at $-0.259$. For this event, extending the protection improves the recovery of mass ratio and latitude, with a different response in distance and spin. Both runs retain the coalescence itself. Measuring the gain over an unprotected merger, or choosing a protection width for a population, would require an unprotected control and repeated injections across noise and gap realizations.

\section{Discussion and conclusions} \label{sec:discussion}

For loud massive black hole mergers with a protected coalescence, data gaps matter more through the systematic error of a likelihood that ignores them than through the signal they remove. A binary with a detector-frame total mass of $\sim10^6\,M_\odot$ accumulates almost all of its SNR within hours of coalescence, so the gaps of the realization analyzed here remove only $f=0.26\%$ of $\rho^2$ (section~\ref{subsec:gaps}). A likelihood that ignores them nevertheless makes a template error, the difference between the unwindowed template and the windowed signal, with an SNR of 26.5, close to $\rho\sqrt{f}$, and a diagonal Whittle likelihood misweights the window-correlated data. These two errors, the template error and the neglected correlations between frequency bins, displace the posterior most along the directions the data constrain least, which for merger signals are distance, inclination, and sky position~\cite{CutlerVallisneri2007,Burke2025Gaps}. In the merger-protection experiment, widening the protected interval from 0.1 to 0.5~d moves the gap-agnostic posteriors of the mass ratio and latitude onto the injected values and that of the distance away from it, although restoring data also adds information. The excess scatter of a diagonal Whittle likelihood is a property of the ensemble of noise realizations~\cite{Burke2025Gaps}; for the single binary studied here, whose gaps lie far from merger, the gap-agnostic MCMC still recovers all parameters within two standard deviations.

These weakly constrained parameters, distance and sky position, are precisely the quantities that turn a merger into an astronomical and cosmological probe. The sky position and distance determine where to search for an electromagnetic counterpart and a host galaxy~\cite{Klein2016MBHB}, and a merger with an identified host becomes a standard siren whose distance precision is limited by its sky localization~\cite{HolzHughes2005}. A gap-induced bias in these parameters would misplace the search and bias the distance--redshift relation.

GFMPE avoids both the template error and the misweighting of correlated bins, because it learns the posterior of the gapped measurement from simulations in which the window acts on signal and noise alike. Across 1000 events its posteriors have the correct coverage; for the binary studied here they recover every parameter within 1.3 standard deviations, use the merger and ringdown to constrain the mass ratio 4.9 times and the latitude 2.4 times more tightly than the band-limited MCMC, and reproduce the physical structure of the problem: the mass--spin and distance--inclination degeneracies and all four equivalent $(\varphi_c,\psi)$ modes of the quadrupole harmonic.

Protection of the merger remains essential. Retaining $\pm2.4$~h around coalescence preserves 96\% of $\rho^2$, and a protected period of about half a day on each side of a predicted merger, as in schemes that forecast the coalescence from the inspiral~\cite{Deng2025MergerProtection,Xu2025MergerTime}, keeps nearly all of it. The merger and ringdown after coalescence carry 43\% of $\rho^2$ and are the part of the signal used for black-hole spectroscopy, tests of the no-hair theorem~\cite{Berti2006Spectroscopy}, and searches for matter around the remnant~\cite{LiangM2026Ringdown}. A gap at coalescence would remove these data and, for a gap-agnostic analysis, create a template error comparable to $\rho$ itself, so protection windows also set how much observation a space-based detector must preserve for strong-field tests of gravity.

Once trained, GFMPE returns the posterior of a new event by integrating the learned velocity field, without any waveform or likelihood evaluation, whereas the MCMC run in appendix~\ref{app:mcmc_comparison} required about $5\times10^7$ likelihood evaluations, four hours on a GPU even with the band restricted to 268 frequency bins. This makes gap-aware inference attractive for the rapid characterization of mergers and as a component of SMBHB analyses within the global fit of space-based data~\cite{Liang2024CNF}, in which the Galactic foreground must also be resolved~\cite{Liang2026Foreground}.

Several limitations define the next steps. The network is trained for a narrow mass range, five-day segments, a coalescence time within $\pm0.005$~d ($\pm7$~min) of the reference epoch, and a merger that is always protected; an unprotected merger, longer observations, and broader priors require new training. Both protection intervals of section~\ref{subsec:protection} are centered on the injected coalescence time, so assessing a strategy triggered by a forecast of the merger would also require propagating the uncertainty of the predicted time. The waveform contains only the quadrupole harmonic; higher harmonics break the distance--inclination and phase--polarization degeneracies~\cite{Marsat2021Bayesian} and should sharpen the extrinsic parameters. The amortized posterior is about three times wider than the MCMC in chirp mass, a resolution limit that importance sampling with the exact gapped likelihood~\cite{Burke2025Gaps,Dax2023ImportanceSampling,Liang2026PhyRSI} or flow-guided Markov chains~\cite{Liang2026FluxMC} can address. A full-band MCMC analysis of the same data realization with the exact gapped likelihood, sampling all equivalent phase--polarization modes, would turn the comparison of section~\ref{subsec:single} into a quantitative test. Looking ahead, because the observing window enters only through the simulator, the same approach applies wherever an interrupted time series can be simulated: to extreme-mass-ratio inspirals and Galactic binaries in space-based data~\cite{Liang2026SpinningEMRI,Liang2026Foreground}, to pulsar timing arrays with their irregular sampling~\cite{Liang2026PTA}, and to time-domain astronomy and other fields in which amortized inference is already in use~\cite{Liang2026Exoplanet,Liang2026PhyRSI}.

\funding{This work is supported by the National Key R\&D Program of China under Grant No.~2025YFE0217300 and the International Partnership Program of the Chinese Academy of Sciences (Grant No.~025GJHZ2023106GC).}

\data{All simulated data and code that support the findings of this study will be made openly available at \url{https://github.com/DaiBi1106/GFMPE} upon acceptance of this article. The simulations use \texttt{Triangle-BBH}~\cite{Triangle}, which computes waveforms and detector responses with \texttt{BBHx}~\cite{Katz2020BBHx} and the \texttt{IMRPhenomD} model~\cite{Husa2016PhenomD,Khan2016}, together with the orbit and noise models of the \texttt{Triangle} simulator~\cite{Triangle}; the MCMC analyses use \texttt{Eryn}~\cite{Karnesis2023}.}

\appendix

These appendices complement the concise descriptions in the main text. Appendix~\ref{app:mcmc_comparison} describes the MCMC analyses and presents the MCMC and GFMPE posteriors summarized in table~\ref{table:injection}. Appendix~\ref{app:noise} summarizes the instrumental noise model. Appendix~\ref{app:method_details} specifies the flow-matching formulation, the network, and the training. Appendix~\ref{app:inference_details} describes the inference procedure, and appendix~\ref{app:calibration} the calibration test.

\section{MCMC analyses} \label{app:mcmc_comparison}

\subsection{Sampler and likelihood}
All MCMC runs in this paper use the same sampler and likelihood and differ only in the data. The log-likelihood is
\begin{equation}
 \ln\mathcal{L}(\boldsymbol{\theta}) = -\frac{2}{T_{\rm obs}}\sum_{I,k}\frac{|\tilde d_I(f_k)-\tilde h_I(f_k;\boldsymbol{\theta})|^2}{S_I(f_k)},
\end{equation}
in which $\tilde d_I$ is the spectrum of the windowed data, $\tilde h_I$ the frequency-domain response to the unwindowed signal over the five-day segment, computed with \texttt{BBHx}, and $S_I$ the nominal noise power spectral density of channel $I$. The likelihood therefore ignores both the window and the correlations it induces between bins~\cite{Burke2025Gaps}. The sum runs over every eighth frequency bin between 0.05 and 5~mHz, 268 bins in total. Since the sum runs only over the selected bins, the prefactor keeps $\Delta f=1/T_{\rm obs}$: the intervening bins are discarded rather than approximated. The priors are those of section~\ref{sec:data}, except that the $t_c$ prior spans $\pm0.01$~d around the injection instead of $\pm0.005$~d around the reference epoch, and the walkers start uniformly within $\pm10^{-3}$ of the injected values in the sampling coordinates $(\log_{10}\mathcal{M}_{c,z},q,\chi_{1z},\chi_{2z},t_c,\varphi_c,\log_{10}D_L,\cos\iota,\lambda,\sin\beta,\psi)$. We use the \texttt{Eryn} ensemble sampler~\cite{Karnesis2023} with stretch moves and exactly two inverse temperatures, $\beta_T=1$ (the posterior) and $\beta_T=0$ (the prior), each with 256 walkers, for $10^5$ steps; a run takes about four hours on one GPU. Because a prior sample is almost never accepted in a swap with the posterior chain, this tempering does not help the walkers move between the separated $(\varphi_c,\psi)$ modes, and the MCMC samples a single mode (section~\ref{subsec:single}). For the window of this event, the template error of this likelihood has an SNR of 26.5 on all retained bins and 9.4 on the 268-bin grid, compared with $\rho=547$ and 130, respectively.

\subsection{Main analysis}
The MCMC posterior of table~\ref{table:injection} and figures~\ref{fig:comparison_corner} and~\ref{fig:mcmc_corner} analyzes five days of gapped data for the same source and window as the GFMPE case, with an independently generated noise realization. We discarded the first 8000 steps, took every tenth remaining step of the cold chain, and pooled the walkers, giving $2\,355\,200$ draws, and converted $\cos\iota$ and $\sin\beta$ to angles before computing the percentiles in table~\ref{table:injection}.

\subsection{Paired protection runs}
The paired runs of figure~\ref{fig:merger_protection} analyze data whose raw mask places a gap over the injected $t_c$, protected according to equation~(\ref{eq:merger_protection}) with $\Delta=0.1$ and 0.5~d; both runs use the same noise realization. Each run discards the first 6000 steps and keeps every tenth step of the cold chain, giving $2\,406\,400$ draws, from which we compute the percentiles shown in figure~\ref{fig:merger_protection}.

\subsection{GFMPE posterior}
\begin{figure}[t!]
  \centering
  \includegraphics[width=\textwidth]{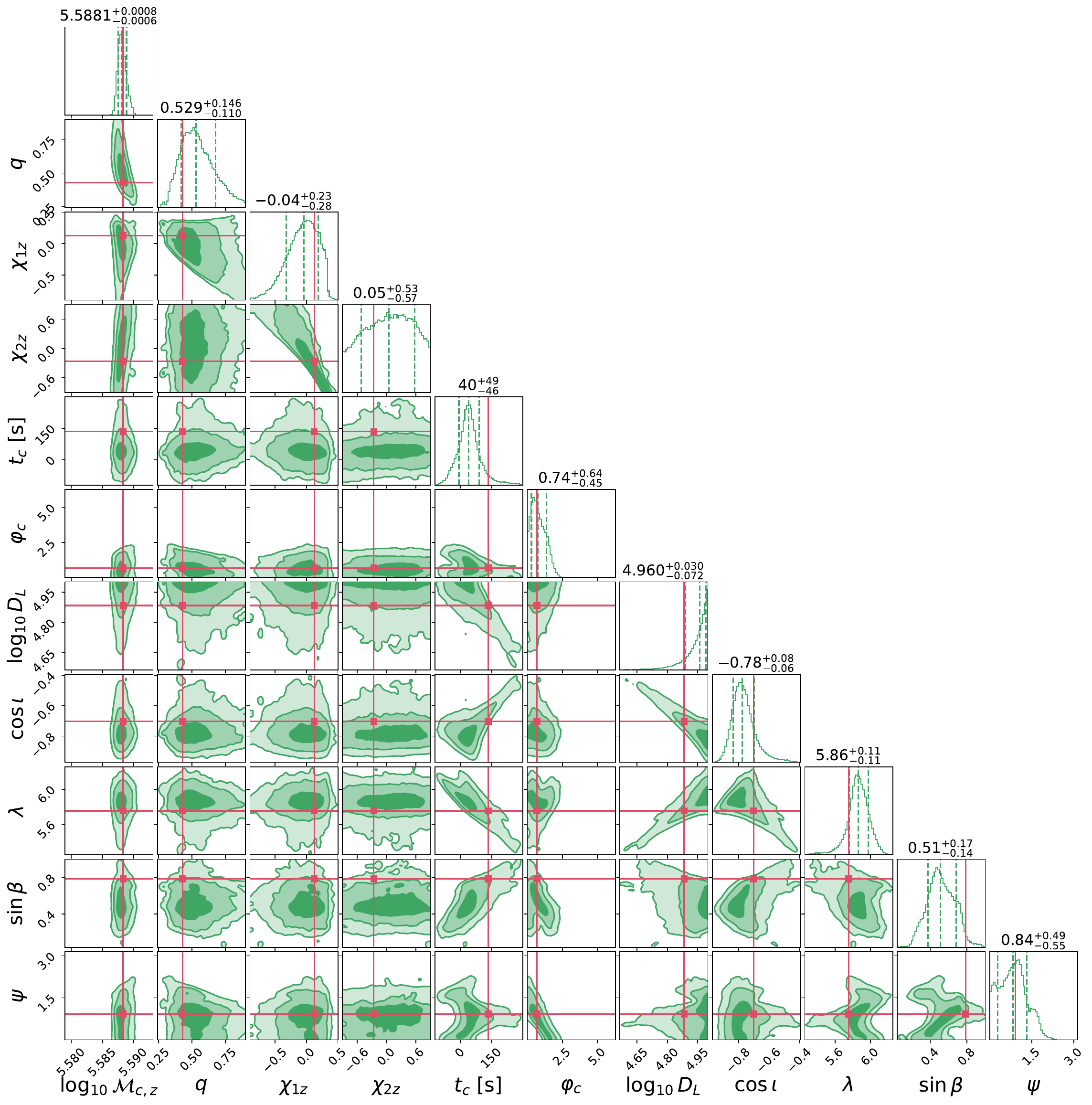}
  \caption{MCMC posterior for the injection in table~\ref{table:injection}, from the cold-chain draws of appendix~\ref{app:mcmc_comparison}. Axes are shared with figure~\ref{fig:GFMPE_corner}: $\mathcal{M}_{c,z}$ is in $M_\odot$, $D_L$ in Mpc, $t_c$ is shown relative to 128.6~d in seconds, and the inclination and latitude as $\cos\iota$ and $\sin\beta$. Diagonal titles give medians and the 16th and 84th percentiles in these coordinates; red lines mark the injection.}
  \label{fig:mcmc_corner}
\end{figure}

\begin{figure}[t!]
  \centering
  \includegraphics[width=\textwidth]{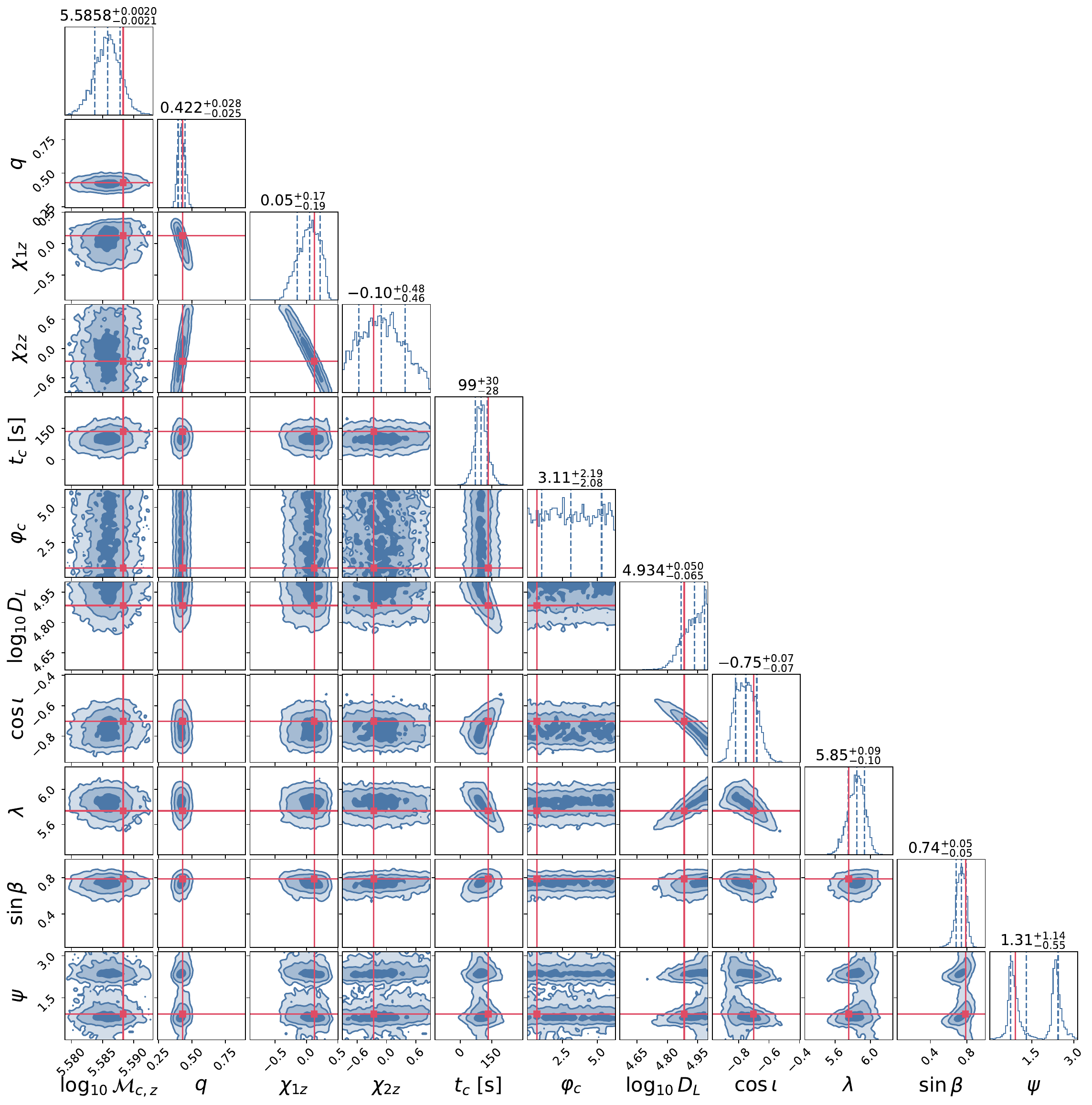}
  \caption{GFMPE posterior for the source parameters in table~\ref{table:injection}, on the axes of figure~\ref{fig:mcmc_corner}. The diagonal panels show the one-dimensional marginals with the 16th, 50th, and 84th percentiles, and the off-diagonal panels the joint constraints; red lines mark the injection. Note the correlations among $q$, $\chi_{1z}$, and $\chi_{2z}$, the correlation between $D_L$ and $\cos\iota$, and the bimodal $\psi$ marginal with a nearly flat $\varphi_c$ marginal produced by the exact phase--polarization degeneracy of the quadrupole harmonic.}
  \label{fig:GFMPE_corner}
\end{figure}

Figure~\ref{fig:GFMPE_corner} shows the 4096 GFMPE draws for the same source parameters on the axes of figure~\ref{fig:mcmc_corner}; periodic angles are wrapped into their prior ranges, and the GFMPE percentiles in table~\ref{table:injection} are computed from these draws. Because GFMPE and the main MCMC analysis use independent noise realizations, their comparison holds at fixed source parameters rather than for identical data.

\section{Instrumental noise model} \label{app:noise}

For the simulated observations we compute the noise spectra of the TDI channels from the optical metrology system (OMS) displacement noise and the residual test-mass acceleration (ACC) noise. The amplitudes below are the Taiji design values adopted in the simulator~\cite{Triangle}.

\subsection{Link-noise amplitude spectral densities}
We adopt the following amplitude spectral density (ASD) models as functions of frequency $f$:
\begin{equation}
\label{eq:oms}
S^{1/2}_{\mathrm{OMS}}(f) = 8 \times 10^{-12} \,
\sqrt{1+\left(\frac{2\,\mathrm{mHz}}{f}\right)^4}
\, \mathrm{m\,Hz^{-1/2}},
\end{equation}
\begin{equation}
\label{eq:acc}
\begin{aligned}
S^{1/2}_{\mathrm{ACC}}(f) &= 3 \times 10^{-15} \,
\sqrt{1+\left(\frac{0.4\,\mathrm{mHz}}{f}\right)^2} \\
&\quad \times \sqrt{1+\left(\frac{f}{8\,\mathrm{mHz}}\right)^4}
\, \mathrm{m\,s^{-2}\,Hz^{-1/2}}.
\end{aligned}
\end{equation}

\subsection{TDI noise spectra, noise realizations, and windowing}

We combine the link-noise spectra with the second-generation TDI transfer functions~\cite{Tinto2023TDI,Triangle} and the simulated arm light-travel times, which gives the one-sided noise power spectral density $S_I(f)$ of each channel $I\in\{A,E,T\}$. For $N$ samples separated by $\Delta t$, the observation duration is $T_{\rm obs}=N\Delta t$. With time measured from the first sample, our Fourier convention is
\begin{equation}
  \tilde{x}_k = \Delta t \sum_{j=0}^{N-1} x_j \mathrm{e}^{-2\pi\mathrm{i}jk/N},
  \qquad f_k = k/T_{\rm obs}.
\end{equation}
For an interior positive-frequency bin ($0<k<N/2$), we generate the noise coefficient as
\begin{equation}
  \tilde{n}_{I,k} =
  \sqrt{\frac{T_{\rm obs} S_I(f_k)}{4}}\,(a_{I,k}+\mathrm{i}\,b_{I,k}),
\end{equation}
where the $a_{I,k}$ and $b_{I,k}$ are independent standard normal draws. This gives $\mathbb{E}[|\tilde{n}_{I,k}|^2]=T_{\rm obs} S_I(f_k)/2$. The real inverse FFT supplies the conjugate negative-frequency bins, and the network input excludes the DC and Nyquist bins.

The binary availability mask $W(t)$ identifies the contiguous stretches of observed data, and applying a Tukey taper to each stretch gives $w(t)$, with $w(t)=0$ in the gaps. Before transforming back to frequency space, we multiply the sum of the signal and noise by this tapered window, as in section~\ref{subsec:gapped_input}. In the FFT implementation, the factor $1/\Delta t$ that converts the inverse real FFT to physical time samples cancels the $\Delta t$ in the subsequent forward transform. We divide each retained complex coefficient by $\sqrt{T_{\rm obs} S_I(f_k)/4}$ to obtain the network input; before windowing, the rescaled noise of the archived realization has unit variance in each real and imaginary component, and windowing lowers it to about 0.83, close to the mean of $w(t)^2$. This pseudo-whitening rescales the coefficients while preserving the correlations between frequency bins induced by $w(t)$.

\section{Model and training} \label{app:method_details}

\subsection{Notation and conditioning}
For one observation, the network input is a tensor $\mathbf{x}\in\mathbb{R}^{3\times 2\times 21\,077}$ whose axes index the $A$, $E$, and $T$ channels, the real and imaginary spectral components, and the retained frequency bins. The binary mask $W(t)$ identifies the observed segments, and the tapered window $w(t)$ weights the channel data before the Fourier transform and pseudo-whitening described in section~\ref{subsec:gapped_input}. The encoder $E_\eta$ flattens each channel separately and concatenates the outputs of three 800-dimensional linear projections to form the observation embedding $\mathbf{c}=E_\eta(\mathbf{x})$.

\subsection{Flow-matching objective}
Let $\mathbf{y}$ be the standardized parameters of the simulated source. For each training pair $(\mathbf{y},\mathbf{x})$ we independently draw $\boldsymbol{\epsilon}\sim\mathcal{N}(\mathbf{0},\mathbf{I}_{11})$ and $\tau\sim\mathcal{U}(0,1)$. With $\sigma_{\min}=0$, the interpolated state and target velocity are
\begin{align}
  \mathbf{z}_\tau &= (1-\tau)\boldsymbol{\epsilon}+\tau\mathbf{y},\\
  \mathbf{v}_{\rm target} &= \mathbf{y}-\boldsymbol{\epsilon}.
\end{align}
The initial draw $\boldsymbol{\epsilon}$ and the standardized source parameters $\mathbf{y}$ correspond to $\boldsymbol{\theta}_0$ and $\boldsymbol{\theta}_1$, respectively, in figure~\ref{fig:framework_arch}. We train the encoder and the ResMLP jointly by minimizing the mean squared error between $\mathbf{v}_\phi(\mathbf{z}_\tau,\tau;\mathbf{c})$ and $\mathbf{v}_{\rm target}$.

\subsection{Network architecture}
The flow time $\tau$ is labeled $t$ in figure~\ref{fig:framework_arch}. The parameter branch concatenates the current state $\mathbf{z}_\tau\in\mathbb{R}^{11}$ with $\sin(k\pi\tau)$ and $\cos(k\pi\tau)$ for $k=1,\ldots,11$. Its 33 components, together with the $2400$ components of $\mathbf{c}$, form the $2433$-dimensional input to the residual velocity network. An initial linear layer expands this input to $8192$ features, and 119 residual blocks in 11 stages of decreasing width ($8192$ to 11) map these features to the 11-dimensional velocity in standardized parameter space. The network has $8.9\times10^8$ trainable parameters, $1.0\times10^8$ of them in the channel projections.

\subsection{Training setup}
We use AdamW with a learning rate of $10^{-4}$ and a weight decay of $10^{-4}$, a three-epoch linear warm-up followed by cosine annealing to $10^{-6}$, gradient clipping at unit norm, and an exponential moving average of the weights with decay 0.9995. Training runs for 800 epochs of 3000 batches of 256 observations simulated on the fly, about $6\times10^8$ observations in total, with the instrumental noise and the gap mask redrawn according to section~\ref{sec:data}, so that no noise realization or window is reused.

\section{Inference procedure} \label{app:inference_details}

Once the GFMPE network is trained, parameter estimation for a new observation samples the learned flow by solving an ordinary differential equation (ODE). The procedure mirrors the preprocessing used during training.

\subsection{Preprocessing and context construction}
Given gapped TDI time series, we apply the same segment-wise tapering and pseudo-whitening as in section~\ref{sec:data} to produce the context tensor $\mathbf{x}_{\text{obs}}$. This step preserves the spectral leakage produced by the gaps, which invalidates stationary-noise likelihoods and which the model is trained to account for.

\subsection{ODE-based posterior sampling}
Unlike MCMC, which requires burn-in and repeated likelihood evaluations, the flow transports a batch of independent Gaussian draws to the posterior in a single integration. We draw base particles $\mathbf{z}_0\sim\mathcal{N}(\mathbf{0},\mathbf{I}_{11})$ and evolve them from $\tau=0$ to $\tau=1$ under the learned velocity field conditioned on the embedding $\mathbf{c}_{\text{obs}}=E_\eta(\mathbf{x}_{\text{obs}})$,
\begin{equation}
  \frac{\mathrm{d}\mathbf{z}_\tau}{\mathrm{d}\tau} = \mathbf{v}_{\phi}(\mathbf{z}_\tau, \tau; \mathbf{c}_{\text{obs}}),
\end{equation}
with the adaptive Dormand--Prince (\texttt{dopri5}) Runge--Kutta integrator at absolute and relative tolerances of $10^{-8}$. We draw 4096 samples for the binary of section~\ref{subsec:single} and 2000 samples for each of the 1000 events of the P--P test (figure~\ref{fig:pp_plot}).

The terminal states $\mathbf{z}_1$ are samples from the approximate posterior in the standardized network space. We map them to physical parameters with the inverse affine transformation, $\boldsymbol{\theta} = \mathbf{z}_1 \odot \boldsymbol{\sigma}_{\theta} + \boldsymbol{\mu}_{\theta}$, where $\boldsymbol{\mu}_{\theta}$ and $\boldsymbol{\sigma}_{\theta}$ are the prior means and standard deviations used for the standardization, and wrap the periodic angles into their prior ranges. Because the flow is defined on the unconstrained space $\mathbb{R}^{11}$, a small fraction of samples can fall outside the prior support of the other parameters (e.g., $q>1$ or $|\chi|>1$); we discard these samples.

\subsection{Computational cost}
Sampling requires only evaluations of the network: no waveform or likelihood is computed, and the samples are independent and can be generated in parallel.

\section{Statistical calibration} \label{app:calibration}

To test the statistical reliability of GFMPE over the population, we perform a coverage analysis with P--P plots over 1000 simulated events drawn from the training prior.

\subsection{Construction of P--P curves}
For each event and each parameter component $\theta_i$, we compute the posterior percentile of the injected value $\theta_i^{\mathrm{true}}$ within the estimated marginal posterior. If the posterior is calibrated, these percentiles are uniformly distributed on $[0,1]$, and the P--P curve is their empirical cumulative distribution function. With posterior samples $\{\theta_{i,s}\}_{s=1}^{N_{\text{samples}}}$, we estimate the percentile as
\begin{equation}
  p_i \approx \frac{1}{N_{\text{samples}}}\sum_{s=1}^{N_{\text{samples}}} \mathbb{I}(\theta_{i,s} \le \theta_i^{\mathrm{true}}),
\end{equation}
where $\mathbb{I}$ is the indicator function.

\subsection{Goodness of fit and confidence band}
We quantify deviations from uniformity with a Kolmogorov--Smirnov test on the percentiles of each parameter, and we overplot an approximate $3\sigma$ confidence band for the empirical cumulative distribution of 1000 uniform draws (figure~\ref{fig:pp_plot}).

\bibliographystyle{iopart-num}
\bibliography{references}

\end{document}